\documentclass[conference,letterpaper]{IEEEtran}
\usepackage{amsmath,amssymb,booktabs,graphicx,array,cite,tabularx}
\usepackage[hidelinks]{hyperref}
\usepackage{microtype}
\hypersetup{pdftitle={Dynamic Identifier Reconfiguration for Automotive CAN Cybersecurity: A Reproducible Evaluation of Synchronization Reliability},pdfauthor={Ashwin Kulkarni},pdfkeywords={automotive cybersecurity, Classical CAN, moving-target defense, synchronization, Monte Carlo}}
\graphicspath{{figures/}}
\title{Dynamic Identifier Reconfiguration for Automotive CAN Cybersecurity: A Reproducible Evaluation of Synchronization Reliability}
\author{\IEEEauthorblockN{Ashwin Kulkarni}\IEEEauthorblockA{\textit{Independent Researcher}\\Canton, Michigan, USA}}
\begin{document}
\maketitle
\begin{abstract}
Dynamic message-identifier reconfiguration is a potential moving-target defense for automotive Controller Area Networks (CAN), but inconsistent activation across electronic control units (ECUs) can undermine availability and the intended security benefit. This paper evaluates three coordination strategies abstracted from a public patent on remote-transmission-request-assisted CAN database switching: distributed database calculation with a fixed coordinator (A2), centralized reference distribution (A3), and rotating-master coordination (A4). A protocol-level Monte Carlo model examines effective control-message loss, shared queuing delay, timing uncertainty and inconsistent ECU inputs. The baseline comprises 144,000 transition trials across four policies and three operating conditions; input-divergence and network-size sweeps contribute a further 264,000 trials. In the ten-ECU nominal scenario, all-ECU success is 78.14\%, 82.07\% and 73.83\% for A2, A3 and A4 respectively; under stress, every evaluated policy falls below 15\%. At 50 ECUs, nominal success for A3 falls to 36.73\%. A conditional probability model cross-checks the simulation, with baseline estimates within 0.41 percentage points of Monte Carlo results. Nominal incremental control occupancy is 0.011--0.055\% at 500 kbit/s and one transition per second under the assumed traffic model. Results expose tradeoffs between distributed calculation, signaling and synchronized activation, motivating explicit recovery requirements for automotive moving-target defenses. This study measures protocol-level consistency, not cryptographic replay prevention, actual CAN wire timing or deployed safety performance. Source code, parameters and experimental outputs accompany the paper.
\end{abstract}

\section{Introduction}
Controller Area Network (CAN) is a pervasive in-vehicle communication technology. Its priority-based arbitration supports embedded control applications, but Classical CAN does not intrinsically authenticate senders or encrypt application payloads \cite{bosch}. Experimental investigations have illustrated security implications of unauthorized access to vehicle networks \cite{koscher,checkoway}. A fixed identifier-to-message mapping can facilitate reuse of previously learned identifiers; changing the mapping is therefore a potential component of a moving-target defense (MTD). Nevertheless, a CAN identifier determines arbitration priority, and ECUs must continue to agree on application meaning. Inconsistent transitions can interrupt legitimate communications or leave stale mappings active.

U.S. Patent 12,506,638 B2 describes remote-transmission-request (RTR)-assisted synchronization of multiple CAN databases \cite{patent}, building on earlier work on shifting CAN message references \cite{earlier}. We abstract three modes from the public disclosure, separating logical information dependencies from unresolved on-wire implementation. The objective is to investigate synchronization reliability under imperfect control delivery, timing and local observations, not to claim a new cryptographic primitive or verify the entire patent embodiment.

\paragraph{Research questions.}
(1) How do loss, timing uncertainty and input divergence affect complete network synchronization across coordination policies? (2) How sensitive is reliability to the number of ECUs and the consistency of local observations? (3) What do consistency and control-traffic metrics establish about identifier-moving defenses, and what remains unvalidated?
\paragraph{Contributions.}
We provide a reproducible comparison of four policies; a conditional probability formulation accounting for shared queue delay and per-ECU uncertainty; an analytical cross-check and scalability experiment for 5--50 ECUs; and an interpretation of identifier consistency, nominal signaling overhead and cybersecurity limitations.

\section{Background and related work}
Classical CAN supports 11-bit and 29-bit identifiers. An RTR frame has no data field and ordinarily solicits a corresponding data frame. Its data-length code (DLC) describes the expected response length, and controller-specific response behavior must be verified \cite{kvaser,bosch}. CAN FD does not support remote frames \cite{canfd}; this study concerns Classical CAN only. An adaptation using another control transport would require separate analysis.

CAN security surveys discuss attack surfaces and defense mechanisms \cite{bozdal}. AUTOSAR Secure Onboard Communication (SecOC) uses authenticators and freshness information \cite{secoc}; identifier remapping provides neither of those properties. Prior work has addressed obfuscated priority assignment while preserving scheduling constraints \cite{obfuscation}, dynamic validation information for CAN moving-target defense \cite{dava}, and identifier and payload shuffling with error detection and receiver recovery evaluated on a CAN testbed \cite{shuffle}. Classical CAN schedulability analysis stresses the connection between identifiers, priorities and deadlines \cite{davis}.

\begin{table}[!t]
\centering\footnotesize\setlength{\tabcolsep}{3pt}
\caption{Conceptual positioning relative to representative approaches; not a quantitative cross-paper benchmark.}
\label{tab:related}
\begin{tabularx}{\columnwidth}{@{}p{0.28\columnwidth}X@{}}
\toprule
Approach & Focus and distinction \\
\midrule
Obfuscated priority assignment \cite{obfuscation} & Identifier diversity with timing constraints; complementary to transition synchronization. \\
DAVA \cite{dava} & Dynamically updated validation state for a CAN moving-target defense. \\
ShuffleCAN \cite{shuffle} & Identifier and payload shuffling with recovery; related MTD mechanism. \\
AUTOSAR SecOC \cite{secoc} & Authentication and freshness, not supplied by identifier changes alone. \\
This study & Coordinated mapping changes under assumed loss, shared delay, clock offset, input divergence and varying node count. \\
\bottomrule
\end{tabularx}
\end{table}
Our focus is the explicit full-network synchronization metric and comparison of RTR-inspired coordination styles (Table~\ref{tab:related}). We do not claim superior security to these approaches or implement them as quantitative baselines; their objectives and assumptions differ.

\section{System and adversary model}
Consider one Classical CAN domain with $n$ participating ECUs, $K$ preinstalled database variants, and protected application messages $S$. Variant $M_k$ maps each message $s\in S$ to an identifier. Signal encoding and payload semantics remain unchanged as the identifier changes. Deployments must avoid collisions with unmodified or reserved traffic, preserve deadline feasibility, fit controller-filter capacity, and handle diagnostic, gateway and network-management compatibility. The model does not validate these deployment properties.

An adversary may observe and record traffic and may have access enabling frame injection. We do not model compromise of an authorized ECU's firmware or protected storage, but the active variant may be observable through traffic or control signaling. No secrecy of the mapping family is assumed, and the simulation does not implement an adaptive adversary or authentication. Identifier moving may reduce the lifetime of previously learned associations; it does not establish source identity or message freshness.

\subsection{Coordination architecture}
\begin{figure*}[!t]
\centering\includegraphics[width=0.96\textwidth]{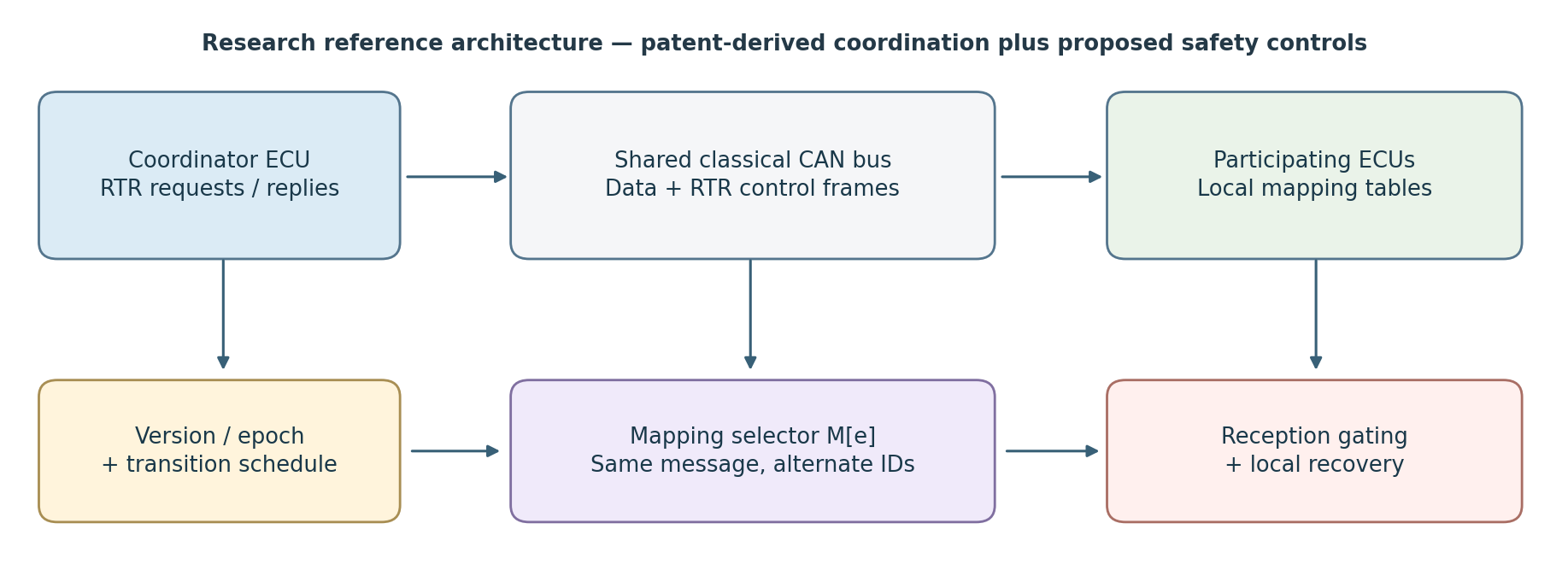}
\caption{Conceptual architecture. RTR coordination and mapping variants derive from the public patent; version/epoch control, reception gating and recovery are proposed design requirements, not simulated or validated.}
\label{fig:architecture}
\end{figure*}

The patent describes inquiries associated with timing, database references and master identity, including an illustrative DLC-related request encoding \cite{patent}. This must not be interpreted as adding physical identifier bits or establishing standards interoperability. Figure~\ref{fig:architecture} distinguishes logical coordination from proposed safety extensions, which are not simulated.

\begin{table}[!t]
\centering\footnotesize\setlength{\tabcolsep}{3pt}
\caption{Coordination policies and assumed logical control-frame counts.}
\label{tab:policies}
\begin{tabularx}{\columnwidth}{@{}lXr@{}}
\toprule
Policy & Information dependency & Bits/change \\
\midrule
A2 & Fixed coordinator announces timing; ECUs derive the database index from local observations. & 55 \\
A3 & Fixed coordinator determines and distributes the database reference. & 165 \\
A4 & Reference distribution plus another modeled master-coordination exchange. & 275 \\
Cycle & Fixed A2/A3/A4 sequence, not adaptive selection. & 165$^*$ \\
\bottomrule
\end{tabularx}
\par\footnotesize $^*$ Mean across sequence. Sizes are illustrative, not validated physical frame lengths.
\end{table}
A2 is directly sensitive to disagreement in local inputs; A3 avoids this particular failure mode by distributing one reference; A4 has an additional coordination exchange. The model does not implement a leader-election algorithm or persistent handover state. The cycle assigns A2/A3/A4 to independent trials by index modulo three; it has no adaptation or optimization.

\subsection{Consistency requirements}
Let $A_i(t)$ be the active mapping epoch at ECU $i$ at time $t$. For message $s$ with participating publisher and subscribers $E(s)$, an ideal invariant is $A_i(t)=A_j(t)$ for $i,j\in E(s)$ whenever that message is accepted. Deployment must preserve timing bounds, check version compatibility and explicitly recover from resets or missed control information. A staged prepare/commit/activate procedure over an authenticated control path, with failure detection and safe degradation, is a future design proposition, not a simulated result or a guarantee of atomicity.

\section{Probabilistic evaluation methodology}
\subsection{Model and scenario parameters}
The baseline evaluates 10 ECUs, 64 variants and 24 protected messages. Each synthetic variant samples distinct identifiers from an abstract pool of 1,024 standard identifiers. For each trial the previous variant, a different next variant and a message index are sampled. This mapping stream is shared across policies; reception and timing draws are policy-specific. The main matrix contains 12,000 trials per method and scenario (144,000 total). Trials are independent logical transitions rather than a continuous network trace.
\begin{table}[!t]
\centering\footnotesize\setlength{\tabcolsep}{3pt}
\caption{Assumed baseline operating conditions, not field-estimated failure rates.}
\label{tab:scenarios}
\begin{tabular}{lrrrr}
\toprule
Scenario & \shortstack{Offered\\load} & \shortstack{Missed\\reception} & \shortstack{Clock\\$\sigma$ (ms)} & \shortstack{Input\\divergence} \\
\midrule
Light & 30\% & 0.1\% & 0.15 & 0.2\% \\
Nominal & 60\% & 1.0\% & 0.35 & 1.5\% \\
Stress & 85\% & 5.0\% & 0.90 & 4.0\% \\
\bottomrule
\end{tabular}
\end{table}
A fixed bit rate $R=500{,}000$ bit/s, one database change per second, a logical lead time $T=6$ ms and clock guard $g=1.5$ ms are used. For each required logical frame of $b$ assumed bits, the delay is $1000b/R$ ms plus an independent exponential variable with mean
\begin{equation}
 \theta(\rho)=0.08+\frac{0.09\rho}{1-\rho}\quad\textrm{ms},
 \qquad 0\leq\rho<1.
\end{equation}
Offered load $\rho$ parameterizes this phenomenological delay, not an actual bus traffic schedule. Frame delays are summed; the shared cumulative arrival time applies to every ECU. Each ECU has an independent exponential processing delay with mean $\tau=0.03$ ms and independent normal clock offset with standard deviation $\sigma$. Each required logical message has independent effective per-ECU reception-failure probability $\ell$. In A2, each ECU independently derives a disagreeing index with probability $d$. The values in Table~\ref{tab:scenarios} are illustrative.

A node succeeds if all required logical frames are received, arrival including processing is below $T$, absolute clock offset is at most $g$, and (A2 only) its local mapping agrees with the reference. All-ECU success requires every node to satisfy these conditions. These assumptions omit physical bus errors, retransmissions, arbitration blocking, bit stuffing, controller filters, cryptographic checks, common-mode reception failures and reset recovery.

\subsection{Analytical cross-check}
For mode $j$, let $m_j$ be the number of control frames, $B_j$ their total assumed bits, $w_j=1000B_j/R$ ms, and $a_j=1$ for A2, $0$ otherwise. The sum $Q_j$ of $m_j$ independent exponential queuing delays follows a gamma distribution with shape $m_j$ and scale $\theta(\rho)$. Define
\begin{equation}
\begin{aligned} c(\sigma)&=\Pr(|C|\le g)=\operatorname{erf}\left(\frac{g}{\sqrt{2}\sigma}\right),\\ s_j&=(1-\ell)^{m_j}(1-d)^{a_j}c(\sigma). \end{aligned}
\end{equation}
Conditional on fixed shared queue delay $q<T-w_j$, the all-node success probability is
\begin{equation}
 P_j(\text{all}\mid Q_j=q)=\left[s_j\left(1-e^{-(T-w_j-q)/\tau}\right)\right]^n.
\end{equation}
It is zero otherwise. The shared delay must be integrated after raising the conditional per-node probability to $n$, rather than assuming independent total delays at all ECUs. Thus
\begin{equation}
 \label{eq:predict}
\begin{aligned} P_j(n)&=s_j^n\int_0^{T-w_j}\! \left(1-e^{-(T-w_j-q)/\tau}\right)^n\\ &\quad{}\times \frac{q^{m_j-1}e^{-q/\theta}}{\Gamma(m_j)\theta^{m_j}}\,dq. \end{aligned}
\end{equation}
for $T>w_j$, and zero otherwise. The fixed-cycle estimate is the equal-weight mean of the three predictions. We use Gauss--Legendre quadrature; 128- and 256-point calculations agree to $10^{-9}$ probability on the baseline. The derivation checks the stochastic implementation and exposes the impact of network size. It does not validate the assumptions against real CAN traffic.

\subsection{Metrics and statistical uncertainty}
The principal metric is $x/N$, with $x$ all-ECU successes in $N$ independent trials for a fixed mode. Two-sided 95\% Wilson score intervals \cite{wilson} represent Monte Carlo sampling uncertainty, not external validity. We report only a point estimate for the equal-weight fixed-cycle policy. Pooled node-level and stale-ID metrics are descriptive: nodes share arrival and mapping realizations, so pooled ECU observations cannot be treated as independent Bernoulli samples.

For previous variant $k_0$ and message $s$, the probability of retaining the same identifier under next-variant distribution $p(k)$ is
\begin{equation}
\begin{aligned} &\Pr[M_k(s)=M_{k_0}(s)]\\ &\quad=\sum_{k=1}^K p(k)\mathbf{1}\{M_k(s)=M_{k_0}(s)\}. \end{aligned}
\end{equation}
The experiment instead measures whether an obsolete identifier is absent from the new variant's protected-ID set. An ECU not counted as switched is assumed to accept the old ID for this metric; aliasing to any protected message also counts as acceptance. Stale-ID rejection is membership consistency, not verified application processing, injection defense or authentication.

At change frequency $f$, nominal incremental serialization occupancy is $\Delta U_j=fB_j/R$, excluding retransmissions, error frames, stuffing, arbitration and additional safety exchanges. The reported 95th-percentile delay is the cumulative shared logical control-arrival time conditional on all-ECU success, excluding local processing; it is not a measured activation or worst-case response time.

\section{Results}
\subsection{Baseline synchronization reliability}
\begin{figure}[!t]
\centering\includegraphics[width=\columnwidth]{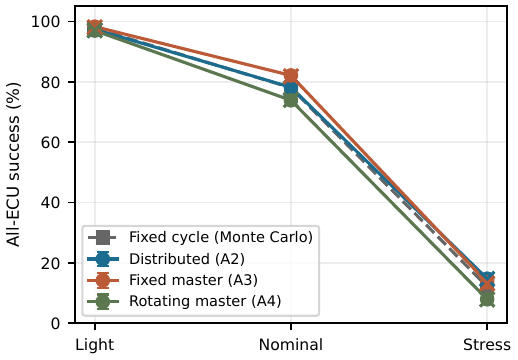}
\caption{Baseline by operating scenario. Circles and 95\% Wilson intervals are Monte Carlo estimates; crosses represent the analytical predictions. Square markers represent the fixed-cycle estimate. Conditions change multiple parameters together.}
\label{fig:sync}
\end{figure}

\begin{table}[!t]
\centering\footnotesize\setlength{\tabcolsep}{2pt}
\caption{All-ECU success, 12,000 trials per row and ten ECUs. Analytic predictions from Eq.~\ref{eq:predict}.}
\label{tab:main}
\begin{tabular}{llrrrr}
\toprule
Scenario & Policy & Count & MC (\%) & \shortstack{95\% Wilson\\CI (\%)} & \shortstack{Analytic\\(\%)} \\
\midrule
Light & A2 & 11,683 & 97.36 & 97.06--97.63 & 97.04 \\
 & A3 & 11,788 & 98.23 & 97.98--98.45 & 98.02 \\
 & A4 & 11,632 & 96.93 & 96.61--97.23 & 97.04 \\
 & Cycle & 11,720 & 97.67 & --- & 97.37 \\
\midrule
Nominal & A2 & 9,377 & 78.14 & 77.39--78.87 & 77.74 \\
 & A3 & 9,848 & 82.07 & 81.37--82.74 & 81.78 \\
 & A4 & 8,860 & 73.83 & 73.04--74.61 & 73.96 \\
 & Cycle & 9,360 & 78.00 & --- & 77.82 \\
\midrule
Stress & A2 & 1,763 & 14.69 & 14.07--15.34 & 14.58 \\
 & A3 & 1,613 & 13.44 & 12.84--14.06 & 13.12 \\
 & A4 & 945 & 7.88 & 7.41--8.37 & 7.81 \\
 & Cycle & 1,446 & 12.05 & --- & 11.84 \\
\bottomrule
\end{tabular}
\end{table}
A3 leads in light and nominal conditions (Table~\ref{tab:main}, Fig.~\ref{fig:sync}). Nominal A3 exceeds A2 by 3.93 percentage points and A4 by 8.23 points (using unrounded estimates). A2 leads under stress at 14.69\%, but all policies have low success. The extra A4 exchange reduces reliability in these modeled scenarios; this is not a general verdict on rotating-master designs, because master resilience and recovery are not represented.
The maximum absolute discrepancy between analytical and Monte Carlo baseline estimates is 0.404 percentage points. Eight of nine fixed-mode predictions lie inside their individual Wilson intervals. Light A2 (97.042\%) is slightly below its 97.056--97.630\% interval; individual intervals do not guarantee simultaneous coverage. The agreement verifies consistency with the specified stochastic model, not empirical calibration.

\subsection{Stale-identifier membership and control traffic}
\begin{table}[!t]
\centering\footnotesize\setlength{\tabcolsep}{3pt}
\caption{Descriptive stale-ID rejection (\%); mapping membership only.}
\label{tab:stale}
\begin{tabular}{lrrrr}
\toprule
Scenario & A2 & A3 & A4 & Cycle \\
\midrule
Light & 97.39 & 97.47 & 97.35 & 97.42 \\
Nominal & 95.25 & 95.75 & 94.71 & 95.25 \\
Stress & 80.60 & 79.77 & 75.26 & 78.40 \\
\bottomrule
\end{tabular}
\end{table}
The simulated mapping family yields 2.35\% stale-ID aliasing to a protected identifier in the next variant. Partial synchronization further reduces rejection (Table~\ref{tab:stale}). For instance nominal A3 rejection is 95.75\%, yet all-ECU success is 82.07\%. A mean receiver-level indicator cannot substitute for a network-wide consistency criterion or an attack-prevention metric.
\begin{table}[!t]
\centering\footnotesize\setlength{\tabcolsep}{3pt}
\caption{Nominal control-traffic accounting and conditional shared arrival.}
\label{tab:over}
\begin{tabular}{lrrr}
\toprule
Mode & \shortstack{Bits/\\change} & \shortstack{Occupancy\\(\%)} & \shortstack{p95 arrival\\(ms)} \\
\midrule
A2 & 55 & 0.011 & 0.78 \\
A3 & 165 & 0.033 & 1.34 \\
A4 & 275 & 0.055 & 1.90 \\
Cycle & 165 & 0.033 & 1.59 \\
\bottomrule
\end{tabular}
\end{table}
Table~\ref{tab:over} gives nominal occupancy and conditional arrival time, excluding actual contention, errors, retries and additional recovery traffic. Per-variant worst-case response-time analysis is necessary before deployment \cite{davis,obfuscation}.

\subsection{Sensitivity to input divergence}
\begin{figure}[!t]
\centering\includegraphics[width=\columnwidth]{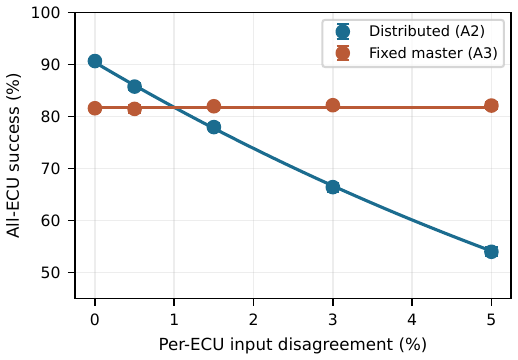}
\caption{Input-disagreement sensitivity. Markers and Wilson intervals are independent Monte Carlo estimates; lines are analytically predicted probabilities at otherwise nominal conditions.}
\label{fig:div}
\end{figure}

Nominal loss, offered load and clock uncertainty are held fixed while $d$ varies from zero to 5\%. Each point uses 12,000 independently seeded trials (120,000 across two methods and five settings). A2 decreases from 90.68\% to 53.99\% success; A3 stays near 82\% because the mode does not depend on local input agreement. Equation~\ref{eq:predict} predicts a crossover near $d=1\%$ for ten ECUs under nominal assumptions (Fig.~\ref{fig:div}). Central reference distribution thus helps with disagreement, but not necessarily master trustworthiness or availability.

\subsection{Scalability with participating ECUs}
A new experiment evaluates $n\in\{5,10,20,50\}$ at nominal conditions with 12,000 trials per mode and size (144,000 additional trials). The ten-node values independently replicate the main nominal setting using different seeds. Mapping family, logical frame count and offered load remain fixed so the experiment isolates the agreement requirement, rather than additional network contention due to more ECUs.
\begin{table}[!t]
\centering\footnotesize\setlength{\tabcolsep}{3pt}
\caption{Nominal all-ECU success by size. MC and analytical percentages; 12,000 trials per policy-size combination.}
\label{tab:scale}
\begin{tabular}{rrrrrrr}
\toprule
 & \multicolumn{2}{c}{A2} & \multicolumn{2}{c}{A3} & \multicolumn{2}{c}{A4} \\
\cmidrule(lr){2-3}\cmidrule(lr){4-5}\cmidrule(lr){6-7}
ECUs & MC & Analytic & MC & Analytic & MC & Analytic \\
\midrule
5 & 87.98 & 88.17 & 90.47 & 90.43 & 85.51 & 86.00 \\
10 & 77.20 & 77.74 & 81.58 & 81.78 & 73.34 & 73.96 \\
20 & 60.34 & 60.43 & 67.57 & 66.87 & 54.37 & 54.70 \\
50 & 28.57 & 28.39 & 36.73 & 36.57 & 22.26 & 22.13 \\
\bottomrule
\end{tabular}
\end{table}
\begin{figure}[!t]
\centering\includegraphics[width=\columnwidth]{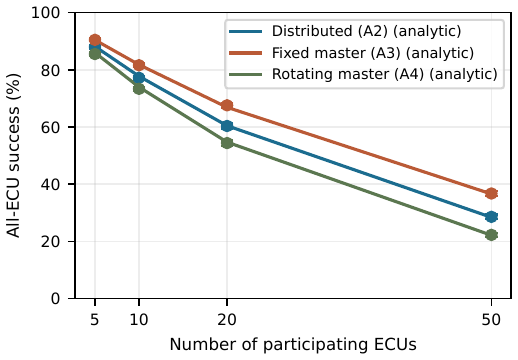}
\caption{Network-size sensitivity at fixed nominal assumptions. Monte Carlo markers with Wilson intervals and analytical lines at tested sizes.}
\label{fig:scale}
\end{figure}
Every mode loses reliability with increasing $n$ (Table~\ref{tab:scale}, Fig.~\ref{fig:scale}). Even nominal A3 falls from 90.47\% at five nodes to 36.73\% at fifty. The $n$-dependent conditional probability product structurally explains the decrease. A larger reconfiguration domain consequently needs explicit recovery, bounded cohorts or other analyzed coordination policies; these numbers do not measure an actual fifty-ECU vehicle.

\section{Discussion and limitations}
The central cybersecurity implication is that a moving-target defense depends on reliable sharing of the current mapping. Distributed calculation reduces assumed signaling but requires aligned observations. Central reference distribution eliminates that divergence mechanism, with reliance on successful and trustworthy coordination. Extra logical messages increase opportunities for modeled loss and delay. Future work should evaluate authenticated epoch and reference messages, bounded activation and recovery states, missed updates, ECU resets and controlled degradation under partial delivery.

The parameters are scenario assumptions, not field estimates. No actual CAN priority arbitration, physical errors, controller filters, correlated or burst reception loss, persistent master failover, safety fallback or cryptographic authentication is implemented. Independent effective reception loss may under- or over-estimate physical reliability. Logical frame sizes are assumptions, and the patent's illustrative RTR/DLC encoding requires controller-specific interoperability testing. Synthetic mapping families neither guarantee collisions are avoided with unmodeled traffic nor establish schedulability. Results also cannot be generalized to CAN FD, which lacks RTR.

An observer may infer the active mapping or obtain the variant family; identifier reconfiguration is not confidentiality, authentication or freshness. Stale-identifier membership results do not establish adaptive-adversary resistance or replay prevention. Automotive deployment would require risk treatment consistent with ISO/SAE 21434 \cite{iso}, appropriate functional safety validation and controlled testing. Priority-aware discrete-event models, correlated-loss experiments, stateful recovery, measured workload calibration and hardware-in-the-loop validation are useful next steps. Quantitative comparison with other MTD mechanisms requires compatible implementations, threat models and metrics.

\section{Conclusion}
Synchronization reliability is a critical condition for dynamic identifier reconfiguration in automotive CAN cybersecurity. Across 408,000 Monte Carlo trials in the main and two sensitivity experiments, centralized reference distribution leads in nominal conditions; distributed selection is sensitive to input disagreement, and extra coordination exchanges reduce success under the stated assumptions. All policies fall below 15\% in the ten-node stress scenario, and larger networks amplify the agreement requirement. A conditional probability model cross-checks these results within the defined assumptions. The findings motivate authenticated coordination, bounded activation and explicit recovery, not claims of validated cryptographic security or safety.

\section*{Reproducibility and transparency}
The complete reproducibility package is also archived on Zenodo (version 1.0.0), DOI: \href{https://doi.org/10.5281/zenodo.25887992}{10.5281/zenodo.25887992}. Ancillary files include the original baseline simulator \texttt{rtr\_sync\_sim.py}, frozen CSV baselines, verification script, analytical/scalability script, scenario parameters, numerical outputs and instructions. The baseline seed is 20261101. Scalability seeds are $20261101+50000+100n+j$, $j=0,1,2$ for A2, A3 and A4. Input-divergence seeds are specified in the source. Runs used Python 3.12.16, NumPy 2.3.5, pandas 2.2.3 and Matplotlib 3.10.8. Fresh-run CSVs matched the original baselines to absolute tolerance $10^{-6}$. Legacy pooled ECU-level Wilson columns are retained only for exact reproduction and are not used for statistical inference here.

This independent study is grounded in publicly disclosed patents \cite{patent,earlier}; the author is the named inventor and the patents are assigned to Hyundai and Kia. The work does not represent employer validation or endorsement. OpenAI ChatGPT assisted with manuscript restructuring, model audit, analytical derivation, simulation extension and preparation of publication files. Numerical results were obtained by executing the disclosed programs. The author is responsible for final verification and scientific content.

\IEEEtriggeratref{7}

\end{document}